# Grakone: A GPU-Native Differentiable Conic Solver for Decision-Focused Learning in Power Systems

Hongzhang Sheng, Tingwei Cao, Dunjian Xie, *Member, IEEE,* and Yan Xu, *Senior Member, IEEE*

***Abstract*—Decision-focused learning has emerged as a new paradigm for power system decision-making, where prediction models are trained to improve downstream decision quality. Its training generally involves two steps: forward optimization under predicted parameters, and backward differentiation to obtain training gradients. However, this process is computationally expensive and may yield numerically unstable gradients at near-degenerate solutions. To address these challenges, this paper proposes and open-sources Grakone, a GPU-native differentiable conic solver. First, the forward optimization computes the optimal solution based on an interior-point method. Then, a perturbation is introduced into the Karush–Kuhn–Tucker (KKT) conditions to obtain a nearby interior point, where the backward differentiation is performed to provide smoothed gradients. A reduced KKT formulation is also derived, which enables the reuse of matrix factorizations between forward and backward computations, thereby accelerating the training process. Finally, the solver is implemented on the GPU to perform batched computations in parallel. Three power system benchmarks covering different problem classes and uncertainty structures are developed to evaluate solver performance. Case studies show that Grakone achieves substantial speedups over existing differentiable optimization solvers while reducing the decision loss.**

## I. INTRODUCTION

MODERN power system operation generally confronts decision-making problems under uncertainty, such as energy storage arbitrage and economic dispatch. Conventionally, these problems are addressed through a predict-then-optimize pipeline, where a prediction model aims to generate the most accurate forecasts for the uncertain parameters, and an optimization model then determines the operational decisions accordingly. However, higher statistical accuracy does not necessarily lead to better downstream decisions [1]. To address this misalignment, decision-focused learning (DFL) incorporates downstream optimization feedback into prediction model training, thereby improving end-to-end decision performance [2].

The key step in DFL training is to obtain the backward training signal capturing the impact of prediction outputs on the optimization solutions. Accordingly, existing methods can be broadly divided into three categories: gradient-free methods, surrogate-based methods, and differentiable optimization methods. Gradient-free methods determine the prediction model parameters by formulating and solving an optimization problem over the training dataset. For instance, a bilevel framework is presented in [3], where the upper level trains the prediction model and the lower level determines the corresponding decisions. By integrating the Karush–Kuhn–Tucker (KKT) conditions of the lower-level problem as upper-level constraints, the bilevel formulation is recast as a single-level problem and can be solved directly. Ref. [4] proposes a unit commitment method for power systems under uncertain renewable generation. The prediction model training problem is then solved via a Lagrangian-relaxation-based approach to accelerate the solution process. Similar approaches can be found in other applications such as reserve sizing [5]. However, such methods typically rely on simple parametric prediction models to maintain computational tractability, and the resulting optimization problem grows rapidly with the size of the training dataset, leading to substantial computational burden and limiting scalability.

By contrast, surrogate-based and differentiable optimization methods enable gradient-based training by providing tractable gradient signals with respect to the prediction outputs. Surrogate-based methods construct tractable surrogate losses that approximate the original decision objective, thereby providing gradients or subgradients for training the prediction model toward better downstream decisions. Typical examples include the smart predict-then-optimize (SPO+) loss and the perturbed Fenchel-Young loss (PFYL) [6], [7]. SPO+ derives a convex upper bound on the prediction-induced decision loss, and provides a subgradient formulation to enable gradient-based training [6]. PFYL introduces random perturbations to the forecasted parameters to give a smooth gradient approximation [7]. These surrogate losses have also been applied to power system operation problems, as in [8], [9]. Nevertheless, such methods generally require specific formulations of both the downstream problem and decision loss. Taking SPO+ and PFYL as examples, the predicted parameters are restricted to the cost vector in the objective function, such as day-ahead electricity prices, while the decision loss measures the prediction-induced additional costs. In power system applications, uncertain parameters such as renewable generation appear as constraint parameters, and decision loss can take more variable forms such as cleared bidding losses. This limits their direct applicability to a broader range of power system problems.

Differentiable optimization methods aim to compute gradients for certain convex mathematical programming classes,

H. Sheng, T. Cao, D. Xie, and Y. Xu (corresponding author) are with the Center for Power Engineering, School of Electrical and Electronic Engineering, Nanyang Technological University, Singapore (email: g220003@e.ntu.edu.sg; tingwei004@e.ntu.edu.sg; dunjian.xie@ntu.edu.sg; xuyan@ntu.edu.sg).

The source code is available at https://github.com/ShenghzNTU/Grakone.

allowing various problem formulations and loss functions. Given the uncertain parameters, these methods generally involve two steps: a forward optimization step that obtains the optimal solution, followed by a backward differentiation step that calculates the gradient of the optimal solution with respect to the uncertain parameters. An early example is OptNet [10]. Given a quadratic programming (QP) problem, OptNet applies implicit differentiation to the KKT conditions at the optimal solution to obtain the derivatives of the solution with respect to the uncertain parameters. This approach has been further applied to generation scheduling and energy storage arbitrage in [11]. Diffcp [12] further extends the supported problem class to general cone programs. It reformulates the optimality conditions as projection equations, and then applies implicit differentiation to obtain the backward gradient. More recently, Moreau [13] follows this formulation and performs both the forward optimization and backward differentiation on the GPU, which enables batched computation.

Despite these advances, there remain two challenges in applying differentiable optimization methods to large-scale and data-intensive power system applications. First, most existing methods typically compute backward gradients at the optimal forward solution. When the forward solution is near-degenerate, the associated KKT system can become ill-conditioned, leading to increased computational burden and potentially numerically unstable backward gradients. Second, existing differentiable conic optimization solvers usually perform the backward differentiation separately from the forward optimization. As a result, a new linear system has to be constructed and solved to compute the gradients, resulting in additional computation time and GPU memory usage.

Motivated by these challenges, this paper develops a differentiable conic optimization solver based on KKT perturbation. The forward optimization computes the optimal solution, and smoothed gradients are then obtained at a perturbed point to mitigate numerical instability. In the backward differentiation, the forward results are reused to eliminate additional matrix factorization, thereby reducing the computational burden. The main contributions are summarized as follows:

1. We propose a differentiable conic optimization method, which obtains smoothed gradients by evaluating the sensitivity of the perturbed interior solution, thus mitigating numerical instability. A reduced KKT matrix formulation is also derived to reuse the factorization results and accelerate backward differentiation.
2. We develop three benchmark problems for DFL in power systems, i.e., energy storage arbitrage, multi-period optimal power flow, and electric vehicle charging station energy management. These benchmarks cover different problem classes, with uncertain parameters in the objective function or the constraints.
3. We develop and open-source Grakone, which implements the proposed method on the GPU. It can be readily applied to batched end-to-end training, achieving high solution accuracy and substantial speedups over existing solvers.

## II. Problem Formulation

We consider a DFL problem where a prediction model first forecasts the uncertain parameters, then an optimization model determines the optimal decisions. Let $\xi$ denote the true uncertain parameters, and based on the input feature $x$, a prediction model $f_\theta(\cdot)$ parameterized by $\theta$ first generates

$$\hat{\xi} = f_\theta(x) \tag{1}$$

where $\hat{\xi}$ denotes the forecasted uncertain parameters. In power system applications, $\xi$ may represent electricity prices, loads, or renewable generation. Then, given $\hat{\xi}$, the downstream decision is obtained by solving the following conic optimization problem:

$$\left[z^*(\hat{\xi}), s^*(\hat{\xi})\right] = \underset{z,s}{\operatorname{argmin}} \frac{1}{2} z^T P z + q(\hat{\xi})^T z \tag{2}$$

$$s.t. Az + s = b(\hat{\xi}), s \in \mathcal{K} \tag{3}$$

where $z$ denotes the decision variables, $s$ denotes the conic variables, $P \succeq 0$ denotes the quadratic objective matrix and $A$ is the constraint coefficient matrix. $\mathcal{K}$ is a product cone consisting of zero, nonnegative, and/or second-order cones. Under these conditions, the optimization problem can be a linear programming (LP), QP, or second-order cone programming (SOCP) problem. $q(\hat{\xi})$ and $b(\hat{\xi})$ are affine functions of $\hat{\xi}$.

Unlike conventional methods, which train the prediction model solely to minimize a statistical prediction error between $\xi$ and $\hat{\xi}$, DFL methods train the prediction model for better downstream decision quality. For each sample $i$, let $\ell(z^*(\hat{\xi}_i), \xi_i)$ measure the quality of the decision $z^*(\hat{\xi}_i)$ under ground truth $\xi_i$. Then, the total training loss and the sample-wise gradient formulation can be defined as (4)–(5).

$$\mathcal{L}(\theta) = \frac{1}{N} \sum_{i}^{N} \ell\left(z^*(\hat{\xi}_i), \xi_i\right), \hat{\xi}_i = f_\theta(x_i) \tag{4}$$

$$\frac{d\ell}{d\theta} = \frac{\partial \ell}{\partial z^*} \frac{\partial z^*}{\partial \hat{\xi}} \frac{\partial \hat{\xi}}{\partial \theta} \tag{5}$$

Since $\partial \ell / \partial z^*$ and $\partial \hat{\xi} / \partial \theta$ can be readily obtained by automatic differentiation or analytical expressions, the key challenge is computing the sensitivity of the optimal solution with respect to the forecasted parameters $\partial z^* / \partial \hat{\xi}$.

## III. Methodology

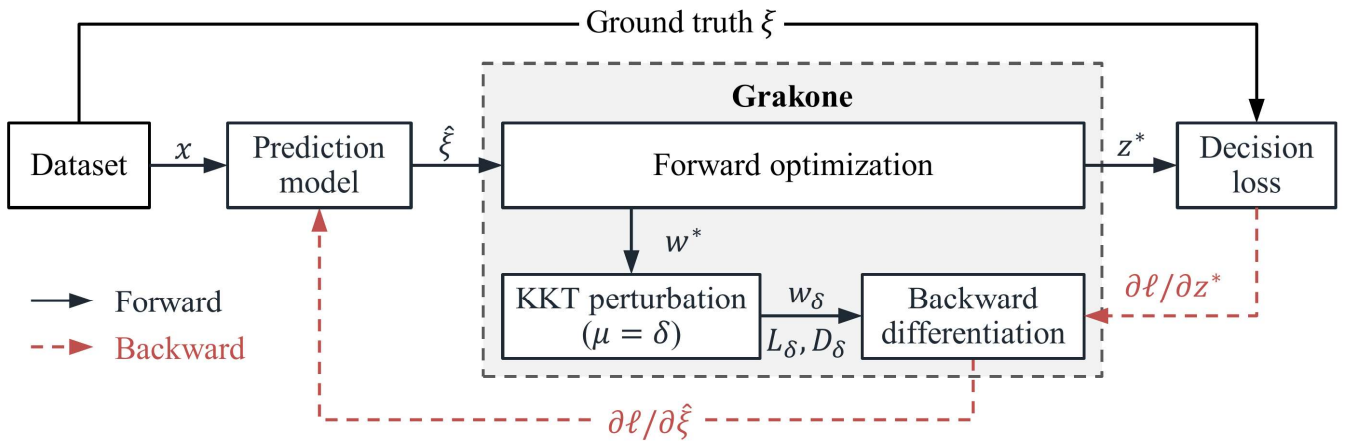

Fig. 1. Overall solution process of the proposed method

To obtain the gradient of the optimal solution with respect to the prediction results $\partial z^* / \partial \hat{\xi}$, Grakone mainly includes two processes: forward optimization and backward differentiation. Given the forecasted parameters $\hat{\xi}$, the forward optimization stage obtains the optimal primal-dual solution $w^* = (z^*, s^*, y^*)$. Then, by introducing a finite perturbation to the KKT complementarity condition and solving the perturbed system, a nearby interior point $w_\delta$ is obtained, and the corresponding KKT matrix $\widetilde{K}_\delta$ is factorized. During the backward differentiation stage, the retained factorization of $\widetilde{K}_\delta$ is reused to compute the smoothed gradient $\partial z_\delta/\partial\hat{\xi}$, which is then propagated to the prediction model. The whole process is illustrated in Fig. 1.

## *A. Forward Optimization*

Given the forecasted input $\hat{\xi}$, the KKT residual function of the optimization problem (2)–(3) can be compactly written as

$$F(w,\hat{\xi}) = \begin{bmatrix} Pz + q(\hat{\xi}) + A^T y \\ Az + s - b(\hat{\xi}) \\ s \circ y \end{bmatrix}, s \in \mathcal{K}, y \in \mathcal{K}^* \tag{6}$$

where $w = (z, s, y)$ collects the primal variables $z$, conic variables $s$, and dual variables $y$, $F$ denotes the KKT residual function, and $\circ$ denotes the Jordan product. At the optimal solution, these residuals satisfy $F(w^*, \hat{\xi}) = 0$.

The solution of (6) can be obtained using a primal-dual interior-point method (IPM) [14]. First, the complementarity condition is perturbed with $\mu > 0$:

$$F_\mu(w,\hat{\xi}) = \begin{bmatrix} r_d \\ r_p \\ r_c \end{bmatrix} = \begin{bmatrix} Pz + q(\hat{\xi}) + A^T y \\ Az + s - b(\hat{\xi}) \\ s \circ y - \mu e \end{bmatrix} \tag{7}$$

where $e$ is zero for the zero cone and equals the corresponding identity element for the other cones. During IPM iterations, the parameter $\mu$ is gradually reduced toward zero as $w$ approaches the optimal solution $w^*$. At the $k$-th iteration, let $w^{(k+1)} = w^{(k)} + \Delta w$. The Newton direction $\Delta w$ is determined such that $r^{(k+1)} = 0$, i.e.,

$$\begin{bmatrix} P(z^{(k)} + \Delta z) + q(\hat{\xi}) + A^T(y^{(k)} + \Delta y) \\ A(z^{(k)} + \Delta z) + (s^{(k)} + \Delta s) - b(\hat{\xi}) \\ (s^{(k)} + \Delta s) \circ (y^{(k)} + \Delta y) - \mu^{(k)} e \end{bmatrix} = 0 \tag{8}$$

Substituting (7) into (8) and ignoring the second-order term $\Delta s \circ \Delta y$, we have

$$\begin{bmatrix} r_d^{(k)} + P\Delta z + A^T \Delta y \\ r_p^{(k)} + A\Delta z + \Delta s \\ r_c^{(k)} + Y^{(k)}\Delta s + S^{(k)}\Delta y \end{bmatrix} = 0 \tag{9}$$

where $Y^{(k)}$ and $S^{(k)}$ are coefficient matrices used to compute the Jordan-product terms, i.e., $Y^{(k)}\Delta s = y^{(k)} \circ \Delta s$, $S^{(k)}\Delta y = s^{(k)} \circ \Delta y$. By applying standard cone scaling [15] and eliminating $\Delta s$, a reduced KKT system can be obtained as follows.

$$\underbrace{\begin{bmatrix} P & A^T \\ A & -H^{(k)} \end{bmatrix}}_{\widetilde{K}^{(k)}} \underbrace{\begin{bmatrix} \Delta z \\ \Delta y \end{bmatrix}}_{\Delta\widetilde{w}} = -\tilde{r}^{(k)} \tag{10}$$

where $H^{(k)}$ is the symmetric cone-dependent matrix after cone scaling and elimination. $\widetilde{K}^{(k)}$ and $\tilde{r}^{(k)}$ are referred to as the reduced KKT matrix and reduced KKT residual. To obtain $\Delta\widetilde{w}$, $\widetilde{K}^{(k)}$ can be factorized as (11), which gives (12).

$$\widetilde{K}^{(k)} = L^{(k)} D^{(k)} L^{(k)\,T} \tag{11}$$

$$\Delta\widetilde{w} = -L^{(k)-T} D^{(k)-1} L^{(k)-1} \tilde{r}^{(k)} \tag{12}$$

Then, the full Newton direction $\Delta w$ can be recovered from $\Delta\widetilde{w}$ and used to update $w^{(k+1)}$. These steps are repeated while gradually reducing $\mu$ until convergence to the optimal solution $w^* = (z^*, s^*, y^*)$.

## *B. KKT Perturbation*

When the optimal solution $w^*$ is near-degenerate, the KKT system may become ill-conditioned, making direct backward differentiation numerically unstable. To mitigate this issue, we compute the solution sensitivities at a nearby interior point $w_\delta$, as illustrated in Fig. 2.

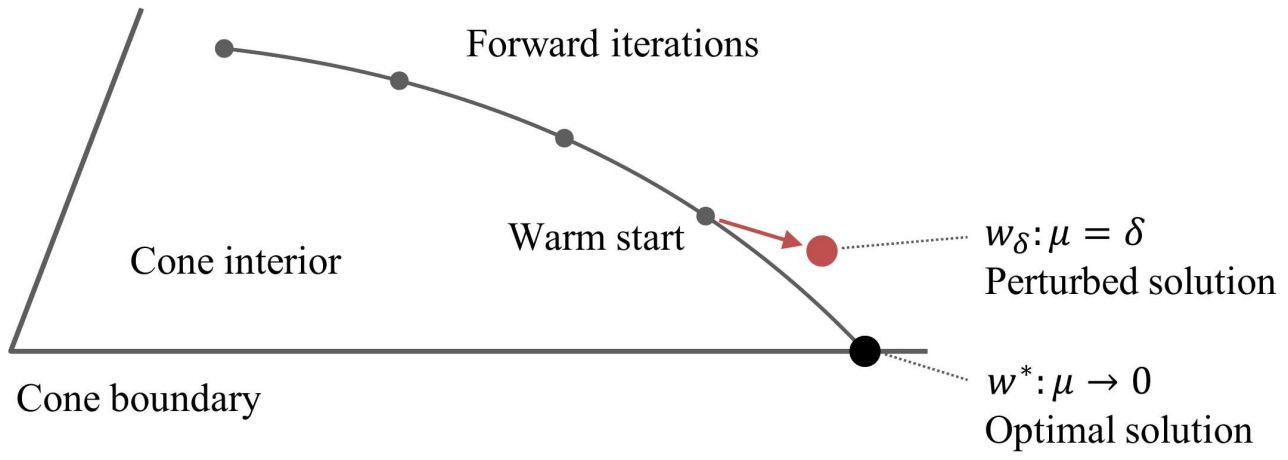

Fig. 2. Illustration of the KKT perturbation

Specifically, we fix $\mu = \delta > 0$ in (7), where $\delta$ is the perturbation level, and the perturbed primal-dual solution $w_\delta$ is then obtained by applying the same Newton iterations in (8)–(12). Then, an additional factorization (11) is performed on the reduced KKT matrix at $w_\delta$, giving (13).

$$\widetilde{K}_\delta = L_\delta D_\delta L_\delta^T, \text{where } \widetilde{K}_\delta = \begin{bmatrix} P & A^T \\ A & -H_\delta \end{bmatrix} \tag{13}$$

The resulting $L_\delta$ and $D_\delta$ are retained for backward differentiation. Since the forward trajectory can be retained to warm-start the fixed-$\delta$ refinement, this process typically requires only a few Newton steps to converge.

## *C. Backward Differentiation*

This subsection derives the backward gradient formulation for $\partial z^*/\partial\hat{\xi}$. First, by approximating $\partial z^*/\partial\hat{\xi}$ with $\partial z_\delta/\partial\hat{\xi}$ at the perturbed point and applying the implicit function theorem to $F_\delta(w_\delta, \hat{\xi}) = 0$, we have

$$\frac{\partial F_\delta}{\partial w} \frac{\partial w_\delta}{\partial \hat{\xi}} + \frac{\partial F_\delta}{\partial \hat{\xi}} = 0 \tag{14}$$

where $\partial F_\delta/\partial\hat{\xi} = \begin{bmatrix} (\partial q(\hat{\xi})/\partial\hat{\xi})^T & -(\partial b(\hat{\xi})/\partial\hat{\xi})^T & 0 \end{bmatrix}^T$, $\partial w_\delta/\partial\hat{\xi}$ denotes the sensitivity of the perturbed primal-dual solution, including those of $z_\delta$, $s_\delta$ and $y_\delta$. However, directly solving (14) requires computing the full sensitivity Jacobian of size $N_w \times N_\xi$, leading to a heavy computational burden. Thus, we instead compute the gradient product $(\partial\ell/\partial z^*)(\partial z_\delta/\partial\hat{\xi})$ in the training gradient (5), reducing the number of unknowns to only $N_w$. To achieve this, define an auxiliary vector $\lambda$ as

$$\left(\frac{\partial F_\delta}{\partial w}\right)^T \lambda = \begin{bmatrix} \dfrac{\partial \ell}{\partial z^*} & 0 & 0 \end{bmatrix}^T, \text{where } \lambda = \begin{bmatrix} \lambda_d^T & \lambda_p^T & \lambda_c^T \end{bmatrix}^T \tag{15}$$

Combining (14) and (15) yields

$$\frac{d\ell}{d\theta} \approx -\lambda^T \frac{\partial F_\delta}{\partial \hat{\xi}} \frac{\partial \hat{\xi}}{\partial \theta} \tag{16}$$

Expanding (15) gives (17), and eliminating $\lambda_c$ yields the reduced system in (18).

$$\begin{bmatrix} P & A^T & 0 \\ 0 & I & Y_\delta \\ A & 0 & S_\delta \end{bmatrix} \begin{bmatrix} \lambda_d \\ \lambda_p \\ \lambda_c \end{bmatrix} = \begin{bmatrix} \left(\dfrac{\partial \ell}{\partial z^*}\right)^T \\ 0 \\ 0 \end{bmatrix} \tag{17}$$

$$\begin{bmatrix} P & A^T \\ A & -H_\delta \end{bmatrix} \begin{bmatrix} \lambda_d \\ \lambda_p \end{bmatrix} = \begin{bmatrix} \left(\dfrac{\partial \ell}{\partial z^*}\right)^T \\ 0 \end{bmatrix} \tag{18}$$

It can be observed that the coefficient matrix in (18) is exactly $\widetilde{K}_\delta$. Hence, the factorization retained from the forward pass can be directly reused to obtain $\lambda_d$ and $\lambda_p$:

$$\begin{bmatrix} \lambda_d \\ \lambda_p \end{bmatrix} = L_\delta^{-T} D_\delta^{-1} L_\delta^{-1} \begin{bmatrix} \left(\dfrac{\partial \ell}{\partial z^*}\right)^T \\ 0 \end{bmatrix} \tag{19}$$

Substituting (19) into (16) gives the final gradient approximation (20). By reusing the previously obtained factorization, the backward pass can be performed without additional factorization or Newton iterations.

$$\frac{d\ell}{d\theta} \approx -\begin{bmatrix} \lambda_d \\ \lambda_p \end{bmatrix}^T \begin{bmatrix} \dfrac{\partial r_d}{\partial \hat{\xi}} \\ \dfrac{\partial r_p}{\partial \hat{\xi}} \end{bmatrix} \frac{\partial \hat{\xi}}{\partial \theta} \tag{20}$$

## *D. Overall Training Process*

The complete training procedure with Grakone is summarized in Algorithm 1, which includes prediction, forward optimization, backward differentiation, and model parameter update. For a mini-batch of $B$ samples, the forward and backward computations are performed in parallel. Then, the model parameters are updated by gradient descent, where $\eta$ denotes the learning rate.

**Algorithm 1**: Overall Training Procedure with the Proposed Solver

**Input:** mini-batch $\mathcal{B} = \{(x_i, \xi_i)_{i=1}^{B}\}$, model parameters $\theta$

**for** each sample $(x, \xi) \in \mathcal{B}$ in parallel **do**

- **Step 0: Parameter prediction**
- Compute forecasted parameters $\hat{\xi} = f_\theta(x)$
- **Step 1: Forward optimization**
- Solve the conic problem by the IPM while gradually decreasing $\mu$, then obtain the converged exact solution $w^*$ and decision $z^*$
- Fix $\mu = \delta$ and obtain a perturbed primal-dual solution $w_\delta$
- Construct the reduced KKT matrix at $w_\delta$ as $\widetilde{K}_\delta = L_\delta D_\delta L_\delta^T$
- **Step 2: Backward differentiation**
- Compute loss $\ell(z^*(\hat{\xi}), \xi)$ and $\partial \ell / \partial z^*$
- Compute $\lambda_d$ and $\lambda_p$ using the retained $L_\delta$ and $D_\delta$ by (19)
- Compute $d\ell/d\theta$ by (20)

**end for**

Update $\theta$ using gradient descent $\theta \leftarrow \theta - \eta(\sum_{i=1}^{B} d\ell_i/d\theta)/B$

## *E. Theoretical Properties*

This subsection establishes two theoretical properties of the proposed method. First, Theorem 1 guarantees that the perturbed solution mapping is locally continuously differentiable, providing a theoretical basis for evaluating backward gradients at the perturbed point $w_\delta$. Then, Theorem 2 shows that the perturbation-induced gradient error is bounded by $O(\delta)$ and vanishes as $\delta \to 0$.

**Theorem 1 (Local continuous differentiability of the perturbed solution mapping).**

For a fixed $\delta > 0$, suppose the perturbed KKT system admits an interior primal-dual solution $w_\delta$ and the corresponding reduced KKT matrix $\widetilde{K}_\delta$ is nonsingular. Then, in a neighborhood of the predicted parameter $\hat{\xi}$, the perturbed solution $w_\delta(\hat{\xi})$ is locally continuously differentiable with respect to $\hat{\xi}$.

**Proof.** See Appendix A.

**Theorem 2 (Perturbation-induced gradient error bound).**

Given a training sample, assume the prediction model and the loss function are differentiable. Let $g_0$ denote the gradient in (5) and $g_\delta$ denote its approximation in (20). Suppose the optimal solution $w^*$ is strictly complementary, its KKT Jacobian is nonsingular, and the perturbed solution $w_\delta$ converges to $w^*$ as $\delta \to 0$. Then, there exist constants $C > 0$ and $\bar{\delta} > 0$, independent of $\delta$, such that

$$\|g_\delta - g_0\| \leq C\delta, 0 < \delta \leq \bar{\delta} \tag{21}$$

**Proof.** See Appendix B.

# IV. BENCHMARK PROBLEMS

This section establishes three benchmark problems for DFL in power systems, i.e., energy storage system (ESS) arbitrage, multi-period optimal power flow (OPF) for distribution networks, and electric vehicle (EV) charging station energy management, which are formulated as QP, SOCP, and LP problems. The forecasted parameters are the electricity prices in the objective function for Problem 1, and the photovoltaic (PV) generation and the charging load in the constraints for Problems 2 and 3. These problems cover different problem classes and uncertainty structures, providing a representative benchmark for power system applications.

## *A. Problem 1: Energy Storage Arbitrage*

### *1) Problem Definition*

In an ESS arbitrage problem, the ESS operator aims to charge during low-price periods and discharge during high-price periods. Let $t \in \{t_0, \ldots, T-1\}$ denote the future operating windows. The ESS operator first predicts the electricity prices for the next 24h and then determines the optimal operating plan while ensuring physical feasibility by solving the following optimization problem.

$$\max \sum\nolimits_t \hat{\xi}_t \left(P_t^{\text{es,dc}} - P_t^{\text{es,ch}}\right)\Delta t - \gamma^{\text{reg}} \|P_t^{\text{es}}\|^2 \tag{22a}$$

$$E_{t+1}^{\text{es}} = E_t^{\text{es}} + \left(\eta^{\text{ch}} P_t^{\text{es,ch}} - P_t^{\text{es,dc}} / \eta^{\text{dc}}\right)\Delta t \tag{22b}$$

$$E_{t_0}^{\text{es}} = E_0^{\text{es}}, E_0^{\text{es}} \leq E_T^{\text{es}} \leq \bar{E}^{\text{es}} \tag{22c}$$

$$P_t^{\text{es,ch}} \in \left[0, \bar{P}^{\text{es,ch}}\right], P_t^{\text{es,dc}} \in \left[0, \bar{P}^{\text{es,dc}}\right], E_t^{\text{es}} \in \left[\underline{E}^{\text{es}}, \bar{E}^{\text{es}}\right] \tag{22d}$$

The objective function (22a) maximizes the total profits in a day, where the uncertain parameter $\hat{\xi}_t$ denotes the electricity prices, $P_t^{\text{es,ch}}/P_t^{\text{es,dc}}$ denote the ESS charging/discharging power at time $t$, $\gamma^{\text{reg}}$ is a small regularization coefficient, and $P_t^{\text{es}} = \left[P_t^{\text{es,ch}}, P_t^{\text{es,dc}}\right]^T$ is the vector of the charging and discharging power. Constraint (22b) gives the energy balance of the ESS, where $E_t^{\text{es}}$ denotes the stored energy, $\eta^{\text{ch}}/\eta^{\text{dc}}$ denote the charging/discharging efficiency, and $\Delta t$ is the time interval. Constraint (22c) specifies the initial and terminal stored energy, where $E_0^{\text{es}}$ is the initial energy level. Constraint (22d) gives the numerical bound of the charging, discharging and energy level of the ESS, where $\bar{P}^{\text{es,ch}}/\bar{P}^{\text{es,dc}}$ are the maximum charging/discharging power and $\underline{E}^{\text{es}}/\bar{E}^{\text{es}}$ are the lower/upper bound of the stored energy.

Given the actual electricity prices $\xi_t$, the realized cost of the ESS decision $z$ is the negative of its actual profit:

$$\ell(z, \xi) = \sum\nolimits_t \xi_t \left(P_t^{\text{es,ch}} - P_t^{\text{es,dc}}\right)\Delta t \tag{23}$$

### *2) Problem Parameters*

The electricity price data are obtained from the New South Wales electricity market in Australia during 2022–2024. The time interval is 1h, and the data are chronologically divided into training, validation, and test sets in a ratio of 70%, 15%, and 15%, respectively. The ESS has an energy capacity of 5 MWh and maximum charging and discharging powers of 2.5 MW. The initial energy level is set to 2.5 MWh, i.e., 50% state of charge (SoC), and the charging and discharging efficiencies are both 0.95. The regularization coefficient $\gamma^{\text{reg}}$ is set to 0.01. The resulting QP has 72 variables, 24 equality constraints, and 146 inequality constraints.

## *B. Problem 2: Multi-Period OPF for Distribution Networks*

### *1) Problem Definition*

This test case considers a multi-period OPF problem of a distribution network under uncertain renewable generation. The network operator aims to minimize the network loss over a day by dispatching the distributed energy resources (DERs), including gas turbines (GTs), ESSs, and PV units. The optimization problem can be formulated as follows.

$$\min \sum\nolimits_{jm,t} l_{jm,t} r_{jm} \tag{24a}$$

$$P_{m,t}^{\text{bus}} = \sum\nolimits_{n}^{D} P_{mn,t}^{\text{line}} - \sum\nolimits_{j}^{U} \left( P_{jm,t}^{\text{line}} - r_{jm} l_{jm,t} \right) \tag{24b}$$

$$Q_{m,t}^{\text{bus}} = \sum\nolimits_{n}^{D} Q_{mn,t}^{\text{line}} - \sum\nolimits_{j}^{U} \left( Q_{jm,t}^{\text{line}} - x_{jm} l_{jm,t} \right) \tag{24c}$$

$$v_{j,t} = v_{m,t} + 2\left( P_{jm,t}^{\text{line}} r_{jm} + Q_{jm,t}^{\text{line}} x_{jm} \right) - \left( r_{jm}^2 + x_{jm}^2 \right) l_{jm,t} \tag{24d}$$

$$\left\| \left[ 2P_{jm,t}^{\text{line}} \quad 2Q_{jm,t}^{\text{line}} \quad l_{jm,t} - v_{j,t} \right]^T \right\|_2 \le l_{jm,t} + v_{j,t} \tag{24e}$$

$$\left( P_t^{\text{GT}} \right)^2 + \left( Q_t^{\text{GT}} \right)^2 \le (S^{\text{GT}})^2, P_t^{\text{GT}} \ge 0 \tag{24f}$$

$$\left( \hat{P}_t^{\text{PV}} \right)^2 + (Q_t^{\text{PV}})^2 \le (S^{\text{PV}})^2 \tag{24g}$$

where $l_{jm,t}$ denotes the squared current magnitude on line $jm$ at time $t$, and $r_{jm}$ is the line resistance. Here, the branch flow model [16] is used for the power flow constraints (24b)–(24e), where $P_{mn,t}^{\text{line}}/Q_{mn,t}^{\text{line}}$ are the sending-end active and reactive power from bus $m$ to bus $n$, $U$ and $D$ are the upstream and downstream buses of bus $m$, $v_{j,t}$ is the squared voltage magnitude, and $x_{jm}$ is the line reactance. $P_{m,t}^{\text{bus}}$ and $Q_{m,t}^{\text{bus}}$ are active and reactive power injections at each bus, which are determined by local loads and DER outputs.

The considered DERs include GTs, PV units, and ESSs. The operating constraints of GT are shown as (24f), where $P_t^{\text{GT}}$ and $Q_t^{\text{GT}}$ are the active and reactive power output, and $S^{\text{GT}}$ is the rated capacity of GT. Constraint (24g) gives the modeling of a PV unit, where $\hat{P}_t^{\text{PV}}$ is the forecasted PV output, $Q_t^{\text{PV}}$ and $S^{\text{PV}}$ are the reactive output and rated capacity of the inverter. The ESS operating constraints are the same as (22b)–(22d).

In real-time operation, the forecasted PV output $\hat{P}_t^{\text{PV}}$ serves as an upper limit of the PV active power. The PV output can be calculated as $P_t^{\text{PV}} = \min\{\bar{P}_t^{\text{PV}\prime}, \hat{P}_t^{\text{PV}}\}$, where $\bar{P}_t^{\text{PV}\prime}$ is the actual available PV output. Then, the realized cost is the resulting network loss:

$$\ell(z, \xi) = \sum\nolimits_{jm,t} \tilde{l}_{jm,t} r_{jm} \tag{25}$$

where $\tilde{l}_{jm,t}$ is the squared current magnitude on line $jm$ obtained from the power flow under real-time operation.

### *2) Problem Parameters*

The test system is based on the IEEE 33-bus distribution network [17], whose topology and DER locations are shown in Fig. 3. The network includes two GTs and four PV units, each with a rated capacity of 0.6 MVA, and two ESSs, each with an energy capacity of 0.5 MWh, a maximum charging and discharging power of 0.25 MW, and an initial SoC of 50%. The PV generation data are generated based on weather data from Singapore [18], which are converted into PV power output using pvlib [19]. The training, validation, and test sets cover 2021.01–2024.12, 2025.01–2025.06, and 2025.07–2025.12. The optimization horizon is $T = 24$ with 1h resolution. The resulting SOCP has 3482 variables, 2426 equality constraints, 1110 inequality constraints, and 912 second-order cone constraints.

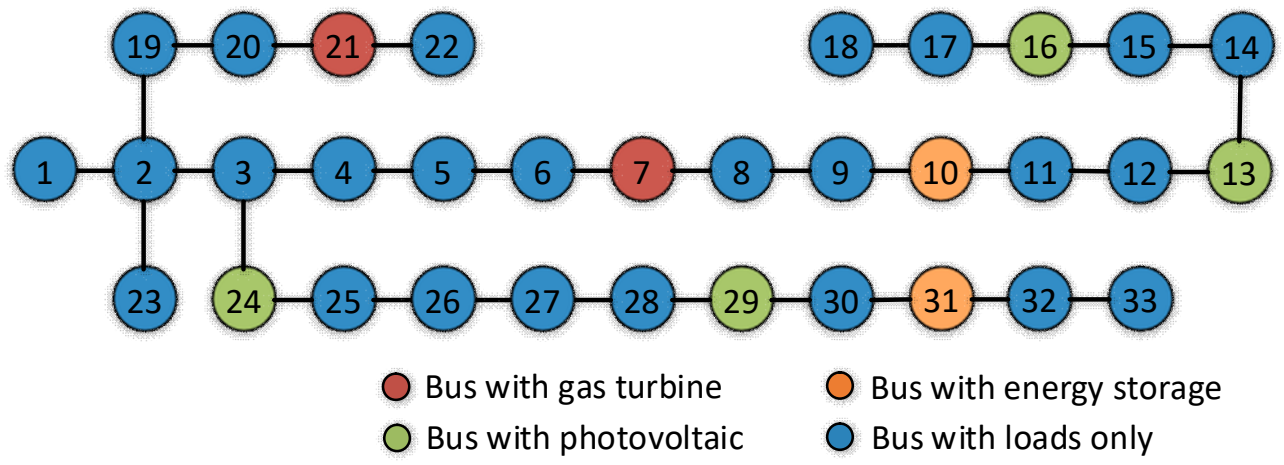

Fig. 3. Topology of the IEEE 33-bus distribution network

## *C. Problem 3: EV Charging Station Energy Management*

### *1) Problem Definition*

This problem considers the day-ahead energy management of an EV charging station equipped with an ESS. The charging station operator aims to minimize the electricity cost and the ESS degradation cost by controlling the charging and discharging of the on-site ESS. The optimization problem can be formulated as follows.

$$\min \sum\nolimits_{t} \left[ \pi_t P_t^{\text{grid}} + c^{\text{deg}} \left( P_t^{\text{es,ch}} + P_t^{\text{es,dc}} \right) \right] \Delta t \tag{26a}$$

$$P_t^{\text{grid}} + P_t^{\text{es,dc}} - P_t^{\text{es,ch}} = \hat{P}_t^{\text{EV}} \tag{26b}$$

$$P_t^{\text{grid}} \ge 0 \tag{26c}$$

where $P_t^{\text{grid}}$ is the power import at time $t$, $\pi_t$ is the electricity price of importing power, $c^{\text{deg}}$ is the degradation cost coefficient of the ESS, and $\hat{P}_t^{\text{EV}}$ is the forecasted charging load. Constraint (26b) gives the power balance of the charging station, and constraint (26c) indicates that power export to the grid is not allowed. The ESS operating constraints are the same as (22b)–(22d).

In real-time operation, the ESS follows the scheduled charging and discharging power, and the remaining charging load is supplied by the grid and billed at the electricity price. Since power export is not allowed, the discharging power is limited by the actual charging load, and the undischarged energy remains in the ESS. The realized cost is calculated as

$$\ell(z, \xi) = \sum\nolimits_{t} \left[ \pi_t \tilde{P}_t^{\text{grid}} + c^{\text{deg}} \left( \tilde{P}_t^{\text{es,ch}} + \tilde{P}_t^{\text{es,dc}} \right) \right] \Delta t \tag{27}$$

where $\tilde{P}_t^{\text{grid}}$, $\tilde{P}_t^{\text{es,ch}}$, and $\tilde{P}_t^{\text{es,dc}}$ are the corresponding results under real-time operation.

### *2) Problem Parameters*

We use charging load data from 12 charging stations in Shenzhen, China [20]. The optimization horizon is 24h with a 15-min resolution. The training, validation, and test sets cover 2022.09–2022.12, 2023.01, and 2023.02. The charging load of each station is normalized, and the ESS of each charging station has a maximum charging and discharging power of 0.5 p.u., a rated capacity of 1 p.u.·h, and a charging/discharging efficiency of 0.95. The initial and terminal SoC are both set to 50%. Following Shenzhen’s time-of-use tariff, the normalized

electricity price is 0.32 during 00:00–08:00, 1.53 during 10:00–12:00 and 14:00–19:00, and 1 otherwise. The degradation cost coefficient $c^{\mathrm{deg}}$ is set to 0.01. The resulting LP has 385 variables, 194 equality constraints, and 674 inequality constraints.

# V. CASE STUDIES

## *A. Simulation Setup*

All experiments are conducted on a PC equipped with an Intel Core i7-12700KF CPU with 128 GB RAM and an NVIDIA GeForce RTX 4060 Ti GPU with 16 GB of memory. The proposed solver is compared with SCS [21], Clarabel [22], and Moreau [13] implemented using CVXPYLayers [23]. SCS and Clarabel perform the forward optimization on the CPU, and Diffcp is used for their backward differentiation. For brevity, these two baselines are denoted as Diffcp-SCS and Diffcp-Clarabel. Moreau performs both the forward optimization and backward differentiation on the GPU. The convergence tolerance of all four solvers is set to $10^{-7}$. The perturbation level $\delta$ of the proposed solver is set to $10^{-7}$. The prediction models are multilayer perceptrons with nonnegative outputs and hidden layers of 256, 128, and 64 neurons in Problem 1, 64 and 64 neurons in Problem 2, and 192 and 96 neurons in Problem 3. In end-to-end training, all models are trained for 40 epochs over five random seeds (42-46) with gradient clipping at a maximum norm of 1, and the final-epoch models are evaluated on the test set. The batch size is 256 for Problems 1 and 3, and 128 for Problem 2.

## *B. Evaluation Metrics*

The performance is evaluated in terms of forward solution accuracy, backward gradient accuracy, computational efficiency, and end-to-end training performance. The forward solution accuracy metrics include the optimality gap $\Delta^f$ and the feasibility residual $\Delta^r$, which can be calculated as follows.

$$\Delta^f = \max_i |f_i - f_i^*| \tag{28}$$

$$\Delta^r = \max_i \|\varphi_i\|_\infty \tag{29}$$

where $f_i$ and $f_i^*$ denote the objective values of the $i$-th test sample obtained by the evaluated solver and the high-accuracy Gurobi reference, and $\varphi_i$ denotes the constraint violations of sample $i$.

The backward accuracy metrics include the cosine distance $\rho^g$ and the relative error $\Delta^g$ (30)-(31), where the reference gradients are obtained using finite differences.

$$\rho^g = 1 - \frac{1}{|\mathcal{C}|} \sum_{i \in \mathcal{C}} \frac{g_i^T g_i^{\mathrm{FD}}}{\|g_i\|_2 \left\|g_i^{\mathrm{FD}}\right\|_2} \tag{30}$$

$$\Delta^g = \frac{1}{|\mathcal{C}|} \sum_{i \in \mathcal{C}} \frac{\left\|g_i - g_i^{\mathrm{FD}}\right\|_2}{\left\|g_i^{\mathrm{FD}}\right\|_2} \tag{31}$$

where $g_i$ and $g_i^{\mathrm{FD}}$ denote the gradient computed by the evaluated solver and the finite-difference reference gradient of the $i$-th test sample, and $\mathcal{C}$ is the set of test samples.

The end-to-end training performance is evaluated by the decision loss, defined as the prediction-induced additional operational cost.

$$\Delta^d = \sum\nolimits_{i \in \mathcal{C}} \left[\ell\left(z^*(\hat{\xi}_i), \xi_i\right) - \ell(z^*(\xi_i), \xi_i)\right] / |\mathcal{C}| \tag{32}$$

## *C. Solution and Gradient Accuracy*

Table I compares the forward solution and backward gradient accuracy of the four solvers in the three problems. All four solvers achieve optimality gaps below $2 \times 10^{-3}$ and feasibility residuals below $4 \times 10^{-6}$, indicating comparable forward accuracy. For backward differentiation in Problems 1 and 2, the gradients of all four solvers are close to the finite-difference reference. In Problem 1, Grakone achieves a mean cosine distance of $4.2 \times 10^{-4}$ and a relative error of $1.1 \times 10^{-2}$, which are comparable to or lower than those of the baselines (approximately $0.2–1.5 \times 10^{-2}$ and $0.9–6.5 \times 10^{-2}$). In Problem 2, Grakone achieves a mean cosine distance of $4.91 \times 10^{-8}$ and a relative error of $3.13 \times 10^{-4}$, which are higher than those of the baselines (approximately $1.6 \times 10^{-8}$ and $1.7 \times 10^{-4}$). In Problem 3, since most of the LP solutions in the test set are non-unique and non-differentiable, reliable reference gradients based on finite differences are only obtained for a small set of samples. On these samples, all four solvers show large deviations from the reference gradients, with mean cosine distances of 0.32–0.38 and relative errors of 0.58–0.67. These results indicate that the proposed perturbation-based method achieves gradient accuracy comparable to the baselines, and the error introduced by the perturbation remains negligible.

Table I Accuracy of Forward and Backward Results

| Problem | Solver | Forward | | Backward | |
| --- | --- | --- | --- | --- | --- |
| | | $\Delta^f$ | $\Delta^r$ | $\rho^g$ | $\Delta^g$ |
| 1 (QP) | Grakone | 3.11e-07 | 8.61e-08 | 4.17e-04 | 1.05e-02 |
| | Moreau | 3.12e-07 | 0 | 1.95e-03 | 9.27e-03 |
| | Diffcp-SCS | 8.82e-07 | 2.39e-06 | 1.44e-02 | 6.39e-02 |
| | Diffcp-Clarabel | 1.68e-07 | 5.23e-09 | 1.46e-02 | 6.47e-02 |
| 2 (SOCP) | Grakone | 2.10e-04 | 8.06e-09 | 4.91e-08 | 3.13e-04 |
| | Moreau | 1.03e-03 | 6.73e-09 | 1.61e-08 | 1.71e-04 |
| | Diffcp-SCS | 2.23e-04 | 3.10e-07 | 1.62e-08 | 1.71e-04 |
| | Diffcp-Clarabel | 1.03e-03 | 6.73e-09 | 1.61e-08 | 1.71e-04 |
| 3 (LP) | Grakone | 1.34e-07 | 1.46e-07 | 3.20e-01 | 6.65e-01 |
| | Moreau | 1.85e-07 | 4.76e-10 | 3.76e-01 | 6.17e-01 |
| | Diffcp-SCS | 2.92e-07 | 3.08e-07 | 3.19e-01 | 5.79e-01 |
| | Diffcp-Clarabel | 1.85e-07 | 4.75e-10 | 3.80e-01 | 6.23e-01 |

## *D. Computational Speed*

To compare the computational speed of different solvers, all solvers are tested with two warm-up runs and five timed runs, and the median per-sample computation time on the three benchmark problems is reported in Fig. 4. As the batch size increases, the per-sample computation times of Moreau and Grakone generally decrease, while those of the CPU-based baselines gradually stabilize. Compared with Moreau, the forward time of Grakone is generally shorter in Problems 1 and 3 and up to 30% longer in Problem 2 due to more iterations, yet its backward time is much shorter in all three problems. Furthermore, Moreau exceeds the GPU memory at a batch size of 1024 in Problem 2, resulting in a sharply increased computation time. This is because Moreau still needs to solve a new linear system to obtain the training gradient in the backward differentiation step, leading to a heavy computational burden. By contrast, Grakone reuses the reduced KKT matrix factorization retained from the forward computation, thereby reducing both computation time and GPU memory usage. As a result, at a batch size of 1024, the proposed solver achieves total computation speedups of 2.26–14.12 times over the CPU-based baselines, and at least 1.68 times over Moreau.

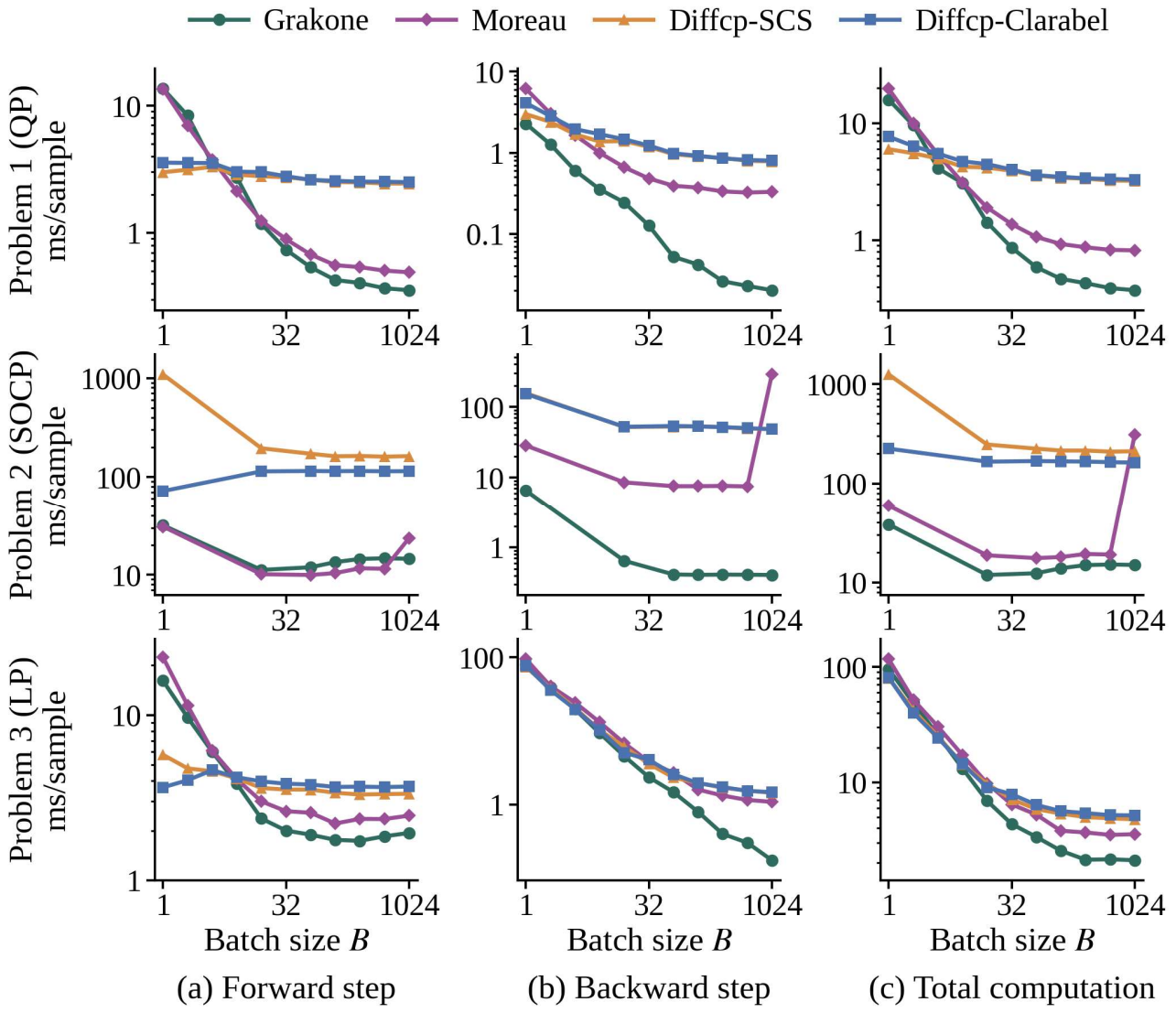

Fig. 4. Per-sample computation time across different batch sizes

## *E. End-to-End Training*

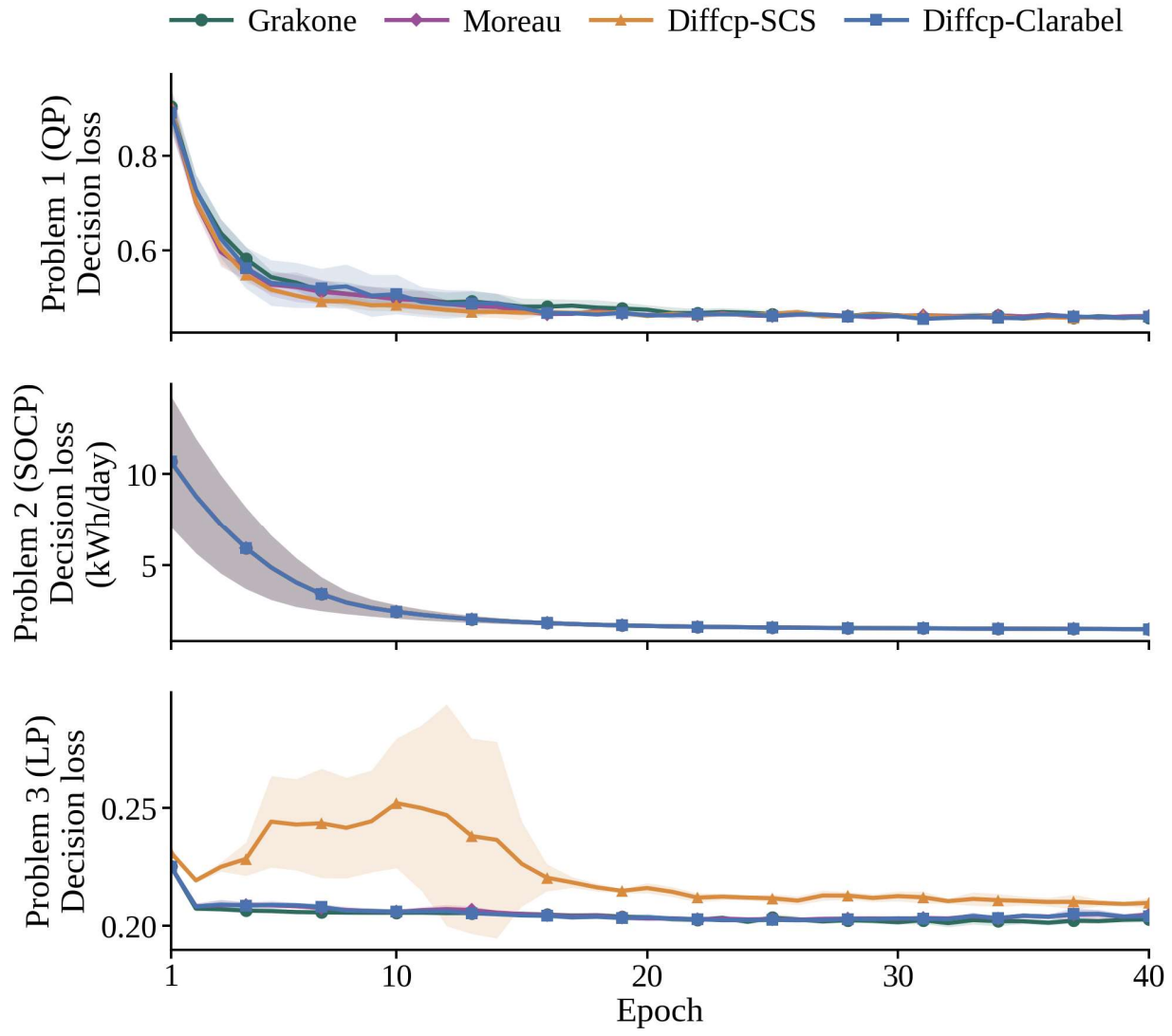

Fig. 5. Validation decision loss during end-to-end training

Fig. 5 presents the validation decision loss of the four solvers in the benchmark problems. The validation decision loss of all four solvers decreases rapidly during the first 10 epochs and gradually stabilizes after approximately 20 epochs, except that the decision loss of Diffcp-SCS in Problem 3 fluctuates noticeably in three of the five seeds. This is because the LP in Problem 3 has non-unique solutions. While the other three solvers are developed on the IPM, SCS is based on the alternating direction method of multipliers. With non-unique solutions, its converged solution can switch to a different optimal solution under small changes of the forecasted parameters, resulting in inconsistent training gradients and the fluctuation of the decision loss. Furthermore, compared with the baselines, Grakone achieves comparable final validation decision loss in Problems 1 and 2, and slightly lower decision loss in Problem 3. This is because in Problems 1 and 2, the decision loss is locally smooth with respect to the forecasted parameters over the tested operating region, resulting in nearly identical learning directions. However, in Problem 3, the optimal solution can be non-unique, leading to numerically unstable gradients at the optimal solution. By contrast, Grakone computes smoothed gradients at a nearby interior point, which mitigates numerical instability and improves gradient quality.

Table II Test Decision Loss and Training Time

| Problem | Solver | Test Decision Loss | Total Training Time (s) |
| --- | --- | --- | --- |
| 1 (QP) | Grakone | 1.121±0.005 | 324±1 |
| | Moreau | 1.121±0.003 | 640±1 |
| | Diffcp-SCS | 1.117±0.004 | 2607±48 |
| | Diffcp-Clarabel | 1.119±0.005 | 2535±7 |
| 2 (SOCP) | Grakone | 1.423±0.006 | 847±1 |
| | Moreau | 1.424±0.006 | 1068±1 |
| | Diffcp-SCS | 1.424±0.006 | 19522±1568 |
| | Diffcp-Clarabel | 1.422±0.005 | 40463±768 |
| 3 (LP) | Grakone | 0.173±0.002 | 114±3 |
| | Moreau | 0.175±0.002 | 192±1 |
| | Diffcp-SCS | 0.181±0.003 | 243±1 |
| | Diffcp-Clarabel | 0.175±0.001 | 254±1 |

Table II gives the test decision loss and total training time of the four solvers. Grakone achieves comparable test decision loss in Problems 1 and 2 and lower test decision loss than the baselines in Problem 3 by 1.0%–4.2%. Moreover, Grakone achieves training speedups of 2.12–47.76 times over the CPU-based baselines and 1.26–1.98 times over Moreau, demonstrating its advantage in computational efficiency.

## *F. Analysis of the KKT Perturbation Method*

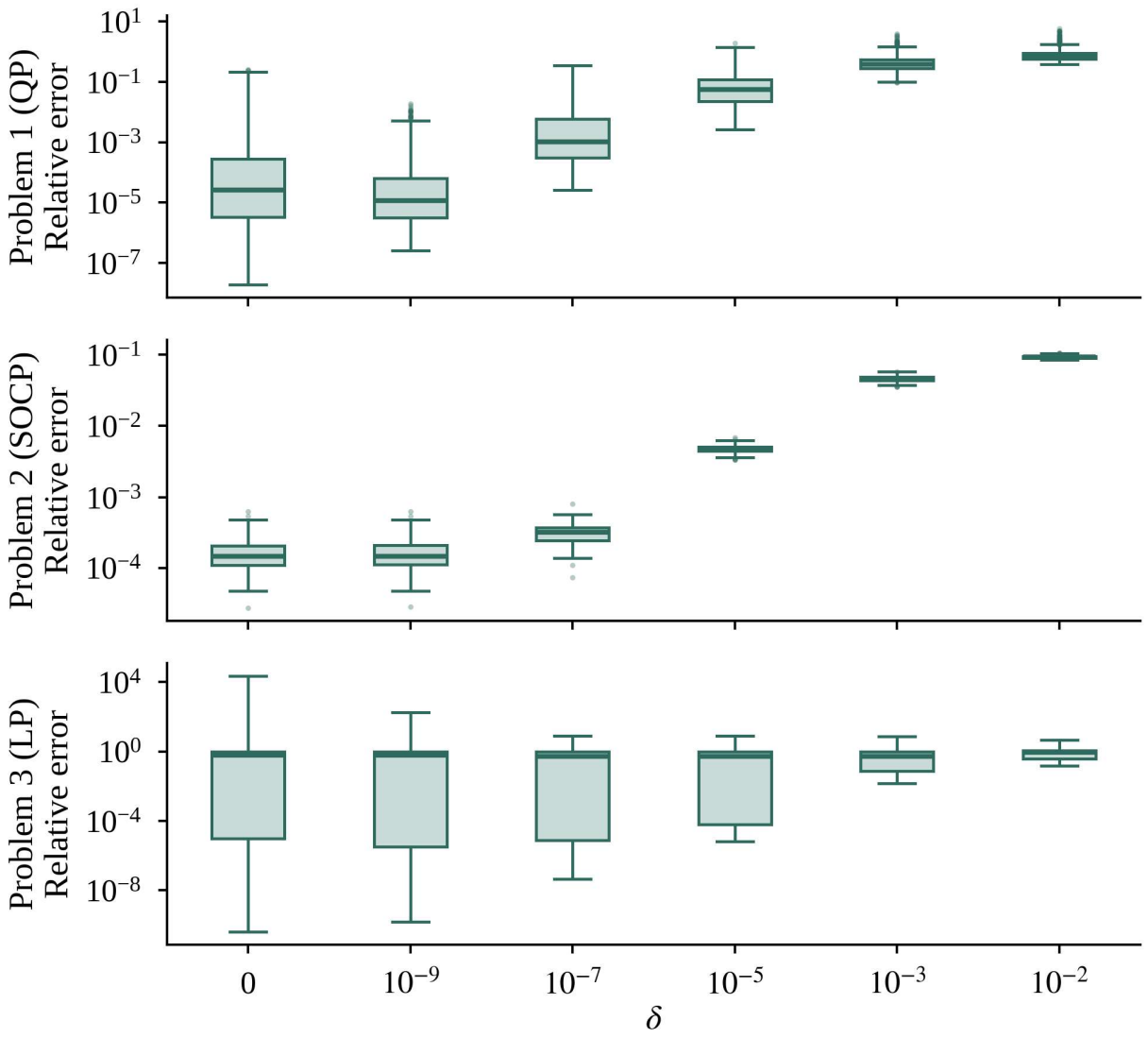

Fig. 6. Relative gradient error of Grakone with different $\delta$

Table III Test Decision Loss of Grakone with Different $\delta$

| $\delta$ | Problem 1 (QP) | Problem 2 (SOCP) | Problem 3 (LP) |
| --- | --- | --- | --- |
| 0 | 1.117±0.002 | 1.423±0.006 | 0.177±0.001 |
| $10^{-9}$ | 1.121±0.005 | 1.424±0.006 | 0.174±0.002 |
| $10^{-7}$ | 1.121±0.005 | 1.423±0.006 | 0.173±0.002 |
| $10^{-5}$ | 1.120±0.004 | 1.394±0.007 | 0.172±0.003 |
| $10^{-3}$ | 1.125±0.004 | 1.485±0.013 | 0.173±0.001 |
| $10^{-2}$ | 1.138±0.008 | 1.684±0.016 | 0.194±0.002 |

This subsection analyzes the performance of Grakone under different perturbation levels $\delta$. Fig. 6 shows the relative gradient errors of the test samples with reference gradients based on finite differences. With the increase of the perturbation level, the gradient error of Problems 1 and 2 generally increases. However, Problem 3 shows a different trend, where its median error remains almost unchanged and its largest errors decrease. This is because the gradient error can be divided into two parts, namely the perturbation-induced error and the conditioning-induced error. When the KKT system is well-conditioned, such as in Problems 1 and 2, the gradient error is dominated by the perturbation-induced error and increases with $\delta$. By contrast, the optimal solutions of a few samples are near-degenerate in Problem 3, resulting in ill-conditioned KKT systems and numerically unstable backward differentiation. In this case, a larger $\delta$ improves the numerical conditions and lowers the conditioning-induced error, thereby reducing the gradient errors of these samples.

Table III gives the test decision loss after end-to-end training with different perturbation levels $\delta$. In Problem 1, the test decision loss remains almost unchanged up to $\delta = 10^{-5}$ and increases at larger $\delta$. This is because in Problem 1, the optimal solution changes continuously with the forecasted prices, and thus a larger $\delta$ mainly adds the perturbation-induced error. In Problems 2 and 3, the test decision loss first slightly decreases at about $\delta = 10^{-5}$ and then increases. This is because a slight perturbation can reduce the conditioning-induced error and smooth the solution mapping, which provides training gradients of better quality. However, as the perturbation level continues to increase, the perturbation-induced error becomes dominant in the gradient error, leading to a higher test decision loss.

## VI. Conclusion

This paper proposes Grakone, a GPU-native differentiable conic solver for DFL in power systems. By introducing a finite perturbation into the KKT complementarity conditions and reusing the reduced KKT matrix factorization, Grakone computes smoothed gradients without additional matrix factorization during backward differentiation. The main findings of the case studies are as follows.

1) Grakone achieves forward solution and backward gradient accuracy comparable to the baselines across all three benchmark problems, with optimality gaps below $3 \times 10^{-4}$ and feasibility residuals below $2 \times 10^{-7}$.

2) The computational speedup of Grakone over the CPU-based baselines generally increases with batch size. At a batch size of 1024, it achieves total computation speedups of 2.26–14.12 times over the CPU-based baselines and at least 1.68 times over Moreau.

3) In end-to-end training, Grakone is 2.12–47.76 times faster than the CPU-based baselines and 1.26–1.98 times faster than Moreau. It also reduces the test decision loss by up to 4.2% compared with the baselines.

## Appendix

### *A. Local Smoothness of the Perturbed Solution Mapping*

Theorem 1 is proved using the implicit function theorem. The implicit function theorem states that, if a system of equations is continuously differentiable and its Jacobian with respect to the unknowns is nonsingular at a solution, then the solution is locally a unique and continuously differentiable function of the parameters. Therefore, we first show that the residual of the perturbed KKT system (7) is continuously differentiable. Denote the zero-cone constraints as $A_0 z = b_0(\hat{\xi})$ and the remaining constraints as $A_c z + s_c = b_c(\hat{\xi})$, the independent unknowns as $v = (z, y_0, y_c, s_c)$, and the resulting full residual by $F(v, \hat{\xi}, \delta)$. The slack variables of the zero cone are fixed at zero and are therefore not included in $v$. With $\mu = \delta$ in (7), the residual is written as

$$F(v, \hat{\xi}, \delta) = \begin{bmatrix} Pz + q(\hat{\xi}) + A_0^T y_0 + A_c^T y_c \\ A_0 z - b_0(\hat{\xi}) \\ A_c z + s_c - b_c(\hat{\xi}) \\ s_c \circ y_c - \delta e \end{bmatrix} \tag{A1}$$

Since the stationarity and feasibility residuals are affine and the Jordan product $\circ$ is bilinear, $F$ is polynomial in $(v, \hat{\xi}, \delta)$ and hence twice continuously differentiable. Next, we show that the Jacobian $J_\delta = \partial F / \partial v|_{(v_\delta, \hat{\xi}, \delta)}$ is nonsingular. Differentiating (A1) with respect to $v$ gives

$$J_\delta = \begin{bmatrix} P & A_0^\top & A_c^\top & 0 \\ A_0 & 0 & 0 & 0 \\ A_c & 0 & 0 & I \\ 0 & 0 & S_{c,\delta} & Y_{c,\delta} \end{bmatrix} \tag{A2}$$

Here, $Y_{c,\delta}$ and $S_{c,\delta}$ are the coefficient matrices in (9) evaluated at $y_{c,\delta}$ and $s_{c,\delta}$. Since $y_{c,\delta}$ is interior, all eigenvalues of $Y_{c,\delta}$ are positive, so $Y_{c,\delta}$ is invertible. Eliminating $s_c$ from (A2) gives

$$\begin{bmatrix} I & 0 & 0 & 0 \\ 0 & I & 0 & 0 \\ 0 & 0 & I & -Y_{c,\delta}^{-1} \\ 0 & 0 & 0 & I \end{bmatrix} J_\delta = \begin{bmatrix} P & A_0^\top & A_c^\top & 0 \\ A_0 & 0 & 0 & 0 \\ A_c & 0 & -Y_{c,\delta}^{-1} S_{c,\delta} & 0 \\ 0 & 0 & S_{c,\delta} & Y_{c,\delta} \end{bmatrix} \tag{A3}$$

Since the matrix multiplying $J_\delta$ in (A3) is nonsingular, $J_\delta$ is nonsingular if and only if the right-hand side of (A3) is nonsingular. Since the last block column of the right-hand side contains only the invertible block $Y_{c,\delta}$, this holds if and only if its upper-left 3×3 block is nonsingular.

It remains to show that this block is the reduced KKT matrix $\widetilde{K}_\delta$ in (13), i.e., $Y_{c,\delta}^{-1} S_{c,\delta} = H_{c,\delta}$, where $H_{c,\delta}$ is the block of $H_\delta$ for the nonnegative and second-order cones. Then, $J_\delta$ is nonsingular by the assumed nonsingularity of $\widetilde{K}_\delta$. Let $W$ denote the scaling matrix at the perturbed solution [15], which satisfies

$$W^{-\top} s_{c,\delta} = W y_{c,\delta}, H_{c,\delta} = W^\top W \tag{A4}$$

According to [24], for a fixed $W$, the complementarity condition is equivalent to its scaled form, i.e.,

$$s_c \circ y_c = \delta e \Leftrightarrow (W^{-\top} s_c) \circ (W y_c) = \delta e \tag{A5}$$

At the perturbed solution, substituting the first equation in (A4) into the scaled form in (A5) gives $(W y_{c,\delta}) \circ (W y_{c,\delta}) = \delta e$, and thus

$$W^{-\top} s_{c,\delta} = W y_{c,\delta} = \sqrt{\delta} e \tag{A6}$$

Differentiating both equations in (A5) at the perturbed solution, substituting (A6), and solving for $ds_c$ gives

$$\begin{aligned} ds_c &= -Y_{c,\delta}^{-1} S_{c,\delta} dy_c \\ ds_c &= -W^\top W dy_c \end{aligned} \tag{A7}$$

Since the two equations in (A5) are equivalent, the two expressions of $ds_c$ in (A7) are equal for any $dy_c$. Together with (A4), this gives

$$Y_{c,\delta}^{-1} S_{c,\delta} = W^\top W = H_{c,\delta} \tag{A8}$$

Since $W^\top W$ is symmetric, $S_{c,\delta} Y_{c,\delta}^{-1} = Y_{c,\delta}^{-1} S_{c,\delta} = H_{c,\delta}$, which is the block obtained when $\lambda_c$ is eliminated from (17). Hence, the upper-left block of the right-hand side of (A3) is $\widetilde{K}_\delta$, and $J_\delta$ is nonsingular. Together with $F \in C^2$, the implicit function theorem yields a locally unique, continuously differentiable mapping $v_\delta(\hat{\xi})$. Since $v_\delta(\hat{\xi})$ is continuous, $s_c$ and $y_c$ remain interior in this neighborhood. Adding back the zero-cone slack variables, which are fixed at zero, gives the same smoothness for $w_\delta(\hat{\xi})$. This proves Theorem 1.

## *B. Perturbation-Induced Gradient Error Bound*

For a given training sample and fixed model parameters $\theta$, the gradient error can be expressed using (5) and (20) as

$$g_\delta - g_0 = \frac{\partial \ell}{\partial z^*} \left( \frac{\partial z_\delta}{\partial \hat{\xi}} - \frac{\partial z^*}{\partial \hat{\xi}} \right) \frac{\partial \hat{\xi}}{\partial \theta} \tag{B1}$$

Since the loss gradient $\partial \ell / \partial z^*$ and the prediction-model Jacobian $\partial \hat{\xi} / \partial \theta$ are independent of $\delta$, the perturbation-induced gradient error arises solely from the change in the solution sensitivity $\partial z_\delta / \partial \hat{\xi}$. Thus, to establish the error bound in (21), it suffices to show that the solution sensitivity is locally Lipschitz continuous with respect to $\delta$ near $\delta = 0$. Since the solution sensitivity is the first-order derivative of $z_\delta$ with respect to $\hat{\xi}$, this property follows if $z_\delta$ is twice continuously differentiable in $(\hat{\xi}, \delta)$.

To show this, we apply the implicit function theorem at the unperturbed solution, treating both $\hat{\xi}$ and $\delta$ as parameters of the KKT system. As established in Appendix A, the KKT residual $F(v, \hat{\xi}, \delta)$ is twice continuously differentiable. Moreover, the Jacobian $J_0 = \partial F / \partial v$ at $(v, \delta) = (v^*, 0)$ is nonsingular by assumption. Therefore, the implicit function theorem guarantees a locally unique solution $v(\hat{\xi}, \delta)$ that is twice continuously differentiable in $(\hat{\xi}, \delta)$ in a neighborhood of the unperturbed solution, with $v(\hat{\xi}, 0) = v^*(\hat{\xi})$.

It remains to show that the perturbed solution $v_\delta$ coincides with this local solution for sufficiently small $\delta > 0$. By the convergence assumption in Theorem 2, $v_\delta \to v^*$ as $\delta \to 0$. Hence, for all sufficiently small $\delta > 0$, $v_\delta$ lies in the neighborhood of $v^*$ where the solution of $F(v, \hat{\xi}, \delta) = 0$ is unique, implying that $v_\delta = v(\hat{\xi}, \delta)$. Since $z_\delta$ is the decision component of $v(\hat{\xi}, \delta)$, it is also twice continuously differentiable. Hence, its sensitivity $\partial z_\delta / \partial \hat{\xi}$ is continuously differentiable in $\delta$ and thus locally Lipschitz continuous. Therefore, there exist constants $L > 0$ and $\bar{\delta} > 0$ such that (B2) holds. Moreover, taking norms on both sides of (B1) and applying (B2) yields (B3), where $C = L \| \partial \ell / \partial z^* \| \| \partial \hat{\xi} / \partial \theta \|$ is independent of $\delta$.

$$\left\| \frac{\partial z_\delta}{\partial \hat{\xi}} - \frac{\partial z^*}{\partial \hat{\xi}} \right\| \leq L\delta, 0 < \delta \leq \bar{\delta} \tag{B2}$$

$$\| g_\delta - g_0 \| \leq L \left\| \frac{\partial \ell}{\partial z^*} \right\| \left\| \frac{\partial \hat{\xi}}{\partial \theta} \right\| \delta = C\delta \tag{B3}$$

This proves Theorem 2.